\documentclass[11pt,a4paper]{article}
\usepackage[margin=0.88in]{geometry}
\usepackage[T1]{fontenc}
\usepackage{lmodern}
\usepackage{microtype}
\usepackage{amsmath,amssymb,booktabs,array,graphicx,float}
\usepackage[dvipsnames]{xcolor}
\usepackage{hyperref}
\usepackage{listings}
\usepackage{caption}
\usepackage{subcaption}
\usepackage{fancyhdr}
\usepackage{orcidlink}
\usepackage{placeins}
\usepackage{enumitem}
\usepackage{xspace}
\hypersetup{colorlinks=true,linkcolor=NavyBlue,citecolor=NavyBlue,urlcolor=NavyBlue,pdftitle={}}
\graphicspath{{figures/}}

\newcommand{\pythia}{\textsc{Pythia}\xspace}

\title{\bfseries GPU Acceleration of Hadronic Rescattering\\ in \pythia 8.3}

\author{%
  Dipesh Bhandari\,\orcidlink{0009-0008-8443-5461}\textsuperscript{1}%
  \thanks{\href{mailto:dbhandari@mail.smu.edu}{\texttt{dbhandari@smu.edu}}}%
  \quad and \quad
  Leif L\"onnblad\,\orcidlink{0000-0003-1269-1649}\textsuperscript{2, 3}%
  \thanks{\href{mailto:leif.lonnblad@fysik.lu.se}{\texttt{leif.lonnblad@fysik.lu.se}}}%
  \\[0.7em]
  {\small\itshape \textsuperscript{1}Department of Physics, Southern Methodist University,
   Dallas, TX 75275, USA}\\
  {\small\itshape \textsuperscript{2}Department of Physics, Lund University, Professorsgatan 1B, BOX 118, 221 00 Lund, Sweden}\\
  {\small\itshape \textsuperscript{3}CERN,Theoretical Physics Department, CH-1211 Geneva 23, Switzerland}%
}

\date{9 December 2026}
\begin{document}
\maketitle

\begin{abstract}
Hadronic rescattering in heavy-ion event generation requires searching a large number of hadron pairs for possible collisions. We present an optimized heterogeneous CPU--GPU implementation of hadronic rescattering in \pythia~8, in which geometrical candidate searches are performed on the GPU while chronological event evolution and stochastic collision decisions remain on the CPU. The optimizations reduce the overhead associated with memory allocation, candidate construction, synchronization, and communication between the CPU and GPU. In a five-event Pb--Pb benchmark at $\sqrt{s_{\mathrm{NN}}}=2.76$~TeV on an NVIDIA A100, the optimized implementation achieves speedup factors of more than 8 relative to the original GPU implementation, more than 12 relative to the reorganized CPU implementation, and more than 40 relative to the default \pythia rescattering. For the tested configurations, the optimized GPU implementation reproduces all six recorded validation outputs of the reorganized CPU implementation byte for byte. Comparisons of charged-hadron longitudinal yields and identified-hadron transverse-momentum spectra show close agreement between the CPU and GPU implementations and similar inclusive distributions to default \pythia~with rescattering enabled. Scattering counts and production-vertex distributions reveal a
difference in regeneration-delay sampling, with improved agreement
with default \pythia~when the delay is sampled separately for each
candidate pair.
\end{abstract}


\section{Introduction}
Monte Carlo event generators provide the collision simulations used to predict Standard Model processes, estimate backgrounds, determine experimental efficiencies, and search for physics beyond the Standard Model. As collider experiments move towards higher luminosities, the demand for simulated events continues to grow. This presents a significant  computational challenge, particularly for the High-Luminosity Large Hadron Collider (HL-LHC) where the required computing resources are expected to exceed those available under conventional resource-growth scenarios \cite{hsfeventgenerators,atlascomputing2022}. 

The cost of generating a large number of events has therefore become an important concern. A study by the HEP Software Foundation (HSF) Physics Event Generator Working Group reported that ATLAS and CMS each produced approximately $10^{10}$ simulated events per year that were subsequently processed through detector simulation and reconstruction. The same study estimated that event generation accounted for approximately $12\%$ and $5\%$ of the computing allocations of ATLAS and CMS, respectively, at the time of the study \cite{hsfeventgenerators}. These requirements are expected to become more demanding as larger simulated samples and more sophisticated theoretical calculations are needed. Reducing the computational cost of event generators is therefore an important part of addressing the computing challenges of future collider experiments. 

The ATLAS 2022 Computing Model projects annual CPU requirements of approximately 44 million HS06-years by 2036 under a conservative software R\&D scenario, compared with approximately 22 million HS06-years under a more aggressive scenario \cite{atlascomputing2022}. HS06-years express processing time weighted by the HEP-SPEC06 CPU performance benchmark, allowing computing requirements to be compared across different processors. Event generation constitutes a significant fraction of this workload: for 2031, approximately 17\% of the projected CPU consumption is attributed to event generation under the
conservative R\&D scenario, rising to approximately 20\% under the aggressive scenario.

CMS reaches a similar conclusion in its 2026 Offline Software and Computing Conceptual Design Report \cite{cmscomputing2026}. The nominal CPU requirements exceed projected resource growth, while R\&D scenarios incorporating GPU acceleration substantially reduce the anticipated CPU demand. These projections motivate algorithms that can use GPUs alongside CPUs.

The computational cost of event generation arises from several stages, including higher-order matrix element calculations, parton showers, hadronization, and subsequent particle interactions and decays. Each presents distinct opportunities and challenges for computational acceleration \cite{hsfeventgenerators}.
    
Graphics processing units (GPUs) can accelerate event generation when the same calculation can be performed independently at many phase-space points. For example, the CUDACPP plugin for \textsc{MadGraph5\_aMC@NLO} evaluates tree-level helicity amplitudes for many phase-space points in parallel \cite{madgraphgpu,madgraphproduction}. For selected high-multiplicity QCD processes, this yields an order-of-magnitude speedup in leading-order event generation \cite{madgraphgpu}. \textsc{Pepper} applies this approach across several stages of parton-level generation, including phase-space sampling, matrix-element evaluation, and event unweighting \cite{pepper}. More recently, the integration of normalizing flows with \textsc{Pepper} in an end-to-end GPU workflow reduced the computational time required to generate unweighted multijet events by up to two orders of magnitude relative to standalone \textsc{Pepper} \cite{pepperflows}.

The opportunities for parallelism change as an event evolves. In a parton shower, each accepted branching changes the state from which the next branching is generated. Seymour and Sule developed a GPU shower algorithm that evolves many independent events in parallel \cite{seymoursule}. Sule subsequently extended the GAPS framework to include a simplified cluster hadronization model and hadronic decays \cite{sulehadronization}.

We will here focus on the last stage of the event generation, where
primary hadrons from the hadronization may scatter against each other
either elastically or inelastically producing new particles. A model
for such \textit{Hadronic Rescattering} has been implemented in
\pythia~8 \cite{pythia83,rescatteringpp,rescatteringAA}, where it is
included together with the handling of hadronic decay. This is an
inherently Markovian process, where each step depends on what happens
in the previous steps. This implies a time ordering, so that two hadrons cannot scatter if one of them has already decayed or has
scattered with a third hadron. At first sight this may seem like a
process that is not suited for parallelism, but there are parts of the
algorithm in \pythia that are inherently parallel.

For each event, the algorithm first goes through all hadron pairs to determine whether, and if so when, they may scatter. These pairwise calculations can be done in parallel. The produced list of \textit{candidate} scatterings are then ordered in time together with the possible decays, to be handled one by one. Once a collision or decay occurs, however, some previously identified candidates for scattering become invalid, and newly produced hadrons can participate in later collisions. This means that new candidates must be obtained by paring the new hadrons with all other hadrons in the event, again something that can be done in parallel.

Clearly the complexity of this algorithm depends on the square of the number of hadrons. For proton collisions at the LHC the rescattering is not very computationally expensive, although time for producing an
event does increase by around 50\%. For heavy-ion collisions, however,
the situation is quite different. Here, events with ten thousand
primary hadrons are not unusual, and the average CPU time per event
may increase by a factor of hundred or more.

In this work we investigate the possible advantages of using a GPU in
tandem with the CPU to increase the speed of generation, by
parallelizing the search for candidate pairs on the GPU while the CPU
processes collisions and decays in chronological order. We build upon the original GPU-assisted rescattering plugin
developed by Lönnblad \cite{lonnbladgpu2024}. In what follows, we will
in section \ref{sec:rescattering} go through in more detail the
Hadronic Rescattering machinery in \pythia and discuss the
computational complexity. Then, in section \ref{algorithm} we discuss
the algorithm currently used in \pythia and present the new GPU-based
algorithm. Section \ref{sec:performance} describes the different
optimizations and improvements we have done to in the new plugin and
present our benchmarking study. Finally we discuss the results of our
physics validation in section \ref{sec:physics_validation}, before we
present our conclusions in section \ref{sec:conclusions}.

\section{Hadronic Rescattering and Computational Challenges}
\label{sec:rescattering}

\subsection{Hadronic rescattering in \pythia~8}
\label{subsec:rescattering_model}
The hadronic rescattering model in \pythia~8 describes secondary interactions between hadrons produced in a collision. Starting from a space--time picture of hadronization~\cite{Ferreres-Sole:2018vgo}, the model describes the propagation, scattering, and decay of produced hadrons \cite{rescatteringpp,rescatteringAA}.

Each hadron is assigned a production vertex $x_i^\mu = (t_i,\mathbf{x}_i)$ and four-momentum $p_i^\mu = (E_i,\mathbf{p}_i)$. Between interactions, hadrons propagate along straight-line trajectories, 
\begin{equation}
    \mathbf{x}_i(t)= \mathbf{x}_i(t_i) + \frac{\mathbf{p}_i}{E_i}(t-t_i).
    \label{eq:hadron_propagation}
\end{equation}

Whether two hadrons can scatter is determined from their relative
trajectories in the center-of-momentum frame of the pair. If the
hadrons are produced at different times, the position of the earlier
particle is propagated to the production time of the later one. Pairs
that are already moving apart at this time, or have a relative impact
parameter above some large cutoff\footnote{This cutoff is set to 5~fm
  by default in \pythia and is kept at this value throughout this
  report.} are excluded from further consideration.

For the remaining pairs, the impact parameter $b$ is defined as the transverse separation of their trajectories at closest approach. The probability of an interaction depends on $b$, the invariant energy of the pair, and the hadron species. In the default Gaussian model,  
\begin{equation}
    P(b) = P_0 \exp\left(-\frac{b^2}{b_0^2}\right), \qquad b_0^2 = \frac{\sigma_{\mathrm{tot}}}{\pi P_0},
    \label{eq: rescattering_prob}
\end{equation}

where $P_0$ is the opacity parameter and $\sigma_{\mathrm{tot}}$ is the total hadronic cross section. The energy and particle-species dependence enters through $\sigma_{\mathrm{tot}}$. An alternative black-disk impact-parameter profile is also available. The cross-section parameterizations are described in detail in Refs.~\cite{rescatteringpp,rescatteringAA}. 

Possible encounters are assigned an interaction time determined from the closest approach in the pair center-of-momentum frame. Scatterings and decays are scheduled chronologically in the overall collision frame, with decay times sampled according to the particle lifetimes. The earliest applicable scattering or decay is selected and executed first. Its outcome changes the hadronic state and may produce new particles that can scatter or decay. Interactions involving particles that have already scattered or decayed are discarded, while possible interactions involving newly produced     hadrons are added to the sequence. This procedure continues until no further applicable interactions remain.

\subsection{Computational complexity}
\label{subsec:rescattering_complexity}

The major computational expense in this model is the search for possible hadron-hadron interactions. For an initial system of $N$ hadrons, the number of distinct pairs is 
\begin{equation}
    N_{\mathrm{pairs}} = \binom{N}{2} =\frac{N(N-1)}{2}.
    \label{eq:hadron_pairs}
\end{equation}

A direct search over all possible pairs therefore requires $\mathcal{O}(N^2)$ evaluations. Most of the pairs will not interact, and inexpensive rejection criteria are used to eliminate them before performing the more involved geometrical calculations. Nevertheless, the initial pair search remains quadratic in the hadron multiplicity.
The computational cost extends beyond the initial search. Each scattering or decay modifies the set of available hadrons, requiring additional searches involving newly produced particles and invalidating previously identified candidates. The total cost therefore depends on both the initial hadron multiplicity and the subsequent interaction history of the event.

\subsection{Constraints on parallel execution}
\label{subsec:parallelization_challenges}
For a fixed hadronic state, the geometrical calculations associated with different hadron pairs are independent and can therefore be performed in parallel. The physical evolution that follows imposes additional constraints: each scattering or decay modifies the hadronic system and may invalidate previously identified interactions. Changing the order of physical interactions can alter the sequence of random-number draws and, consequently, the generated event. The computational challenge is therefore to accelerate independent pairwise calculations while retaining the chronological  and stochastic evolution of the hadronic system. The algorithms described in Section~\ref{algorithm} exploit this separation.

\section{Hadronic Rescattering Algorithms}
\label{algorithm}
We consider three implementations of hadronic rescattering in \pythia~8: the default algorithm, the reorganized CPU algorithm developed by L\"onnblad, and its GPU-assisted extension \cite{lonnbladgpu2024}. Their computational workflows are illustrated in Figs.~\ref{fig:default_cpu_architecture}--%
\ref{fig:original_gpu_architecture}.

\subsection{Original PYTHIA Implementation}
\label{subsec:original_algorithm}

\begin{figure}[!htbp]
    \centering
    \includegraphics[width=\linewidth]
        {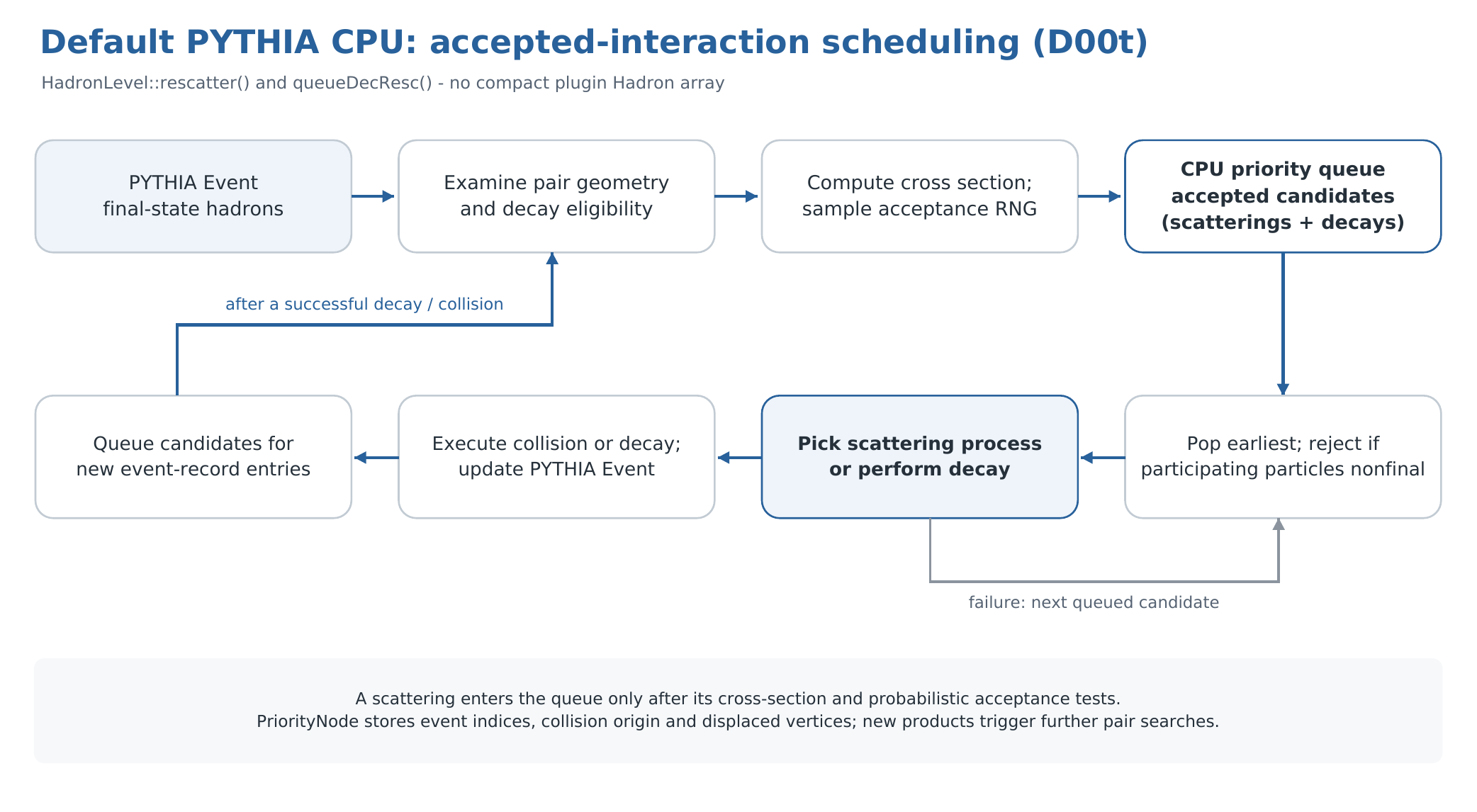}
    \caption{Computational workflow of the default \pythia~hadronic rescattering implementation (D00t).
    Candidate generation includes geometrical checks,
    cross-section evaluation, and stochastic scattering
    acceptance. Accepted interactions and decays are
    processed chronologically using a CPU priority queue.}
    \label{fig:default_cpu_architecture}
\end{figure}

Figure~\ref{fig:default_cpu_architecture} illustrates the default hadronic rescattering algorithm in \pythia~8, implemented in \texttt{HadronLevel::rescatter()} \cite{pythia83,rescatteringpp,rescatteringAA}. It maintains a priority queue\footnote{Here the C++ standard library \texttt{std::priority\_queue} is used, which is based on a heap structure.} of possible scatterings and decays, ordered
by their occurrence times. At the beginning of rescattering, the
algorithm searches the final-state hadrons for possible
interactions. For each pair, it checks the relevant kinematic and
geometrical conditions, evaluates the total hadronic cross section,
and determines the scattering probability from the impact parameter. A
random number is then used to decide whether the interaction should
occur. Only accepted scattering candidates are inserted into the
priority queue.

Each queued scattering is represented by a \texttt{PriorityNode}
containing the indices of the participating particles, the collision
vertex, and the displaced positions of the two incoming hadrons. Decay
candidates are inserted into the same queue, allowing scatterings and
decays to be processed in chronological order. The earliest candidate
is removed from the queue, and the algorithm checks whether its
participating particles are still present in the final state. A
candidate is discarded if either particle has already scattered or
decayed. Otherwise, the corresponding decay or scattering is performed
using the existing physics machinery in \pythia.

When an interaction produces new hadrons, additional candidates are generated by examining the new particles against the existing final-state hadrons. The process continues until no candidates remain. 

The defining feature of this workflow is that the cross-section calculation and stochastic scattering acceptance precede insertion into the priority queue. These calculations may therefore be performed for candidates that afterward become invalid through an earlier scattering or decay.

\subsection{Reorganized CPU Implementation}
\label{subsec:reorganized_algorithm}

\begin{figure}[!htbp]
    \centering
    \includegraphics[width=\linewidth]
        {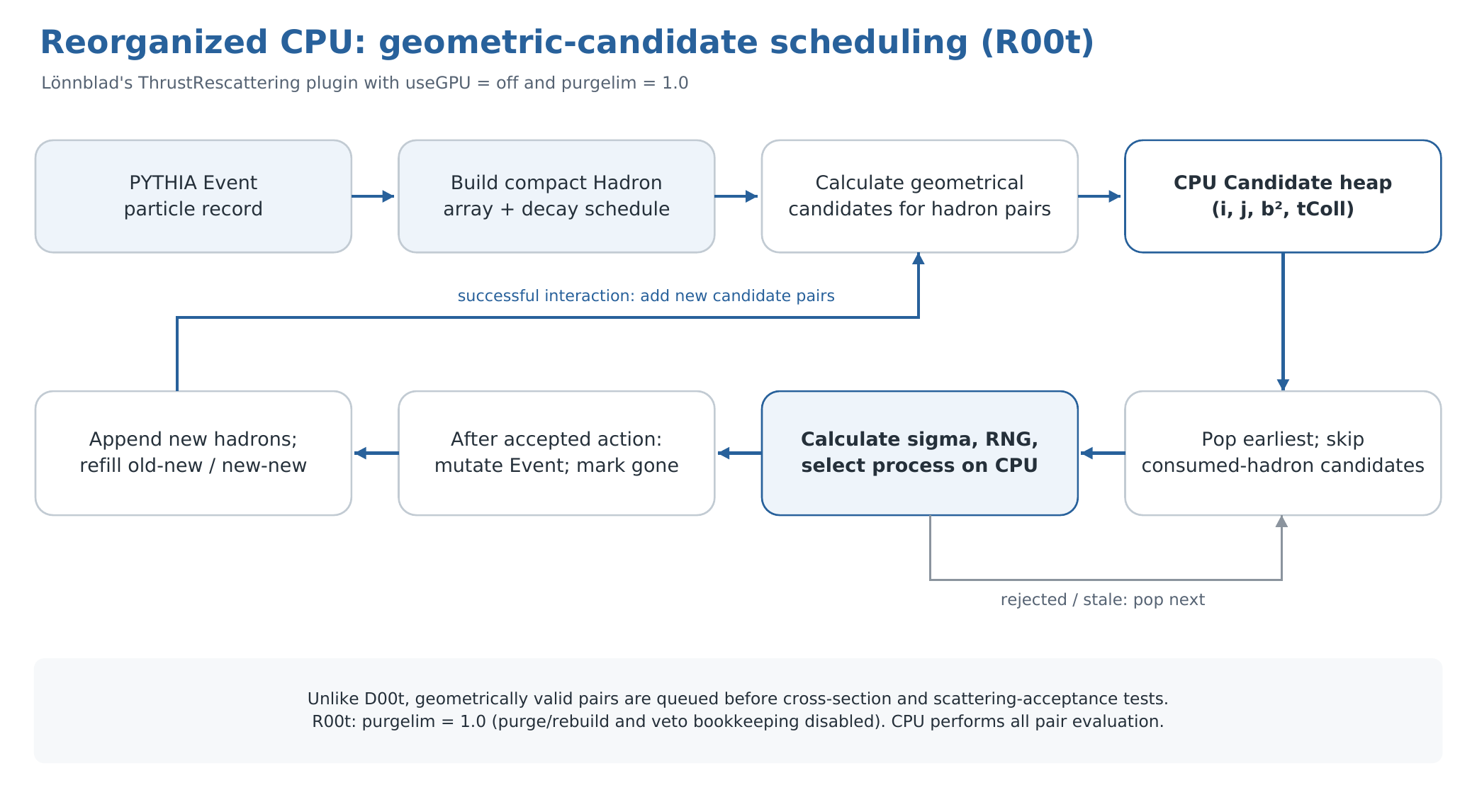}
    \caption{Workflow of the reorganized CPU
    rescattering algorithm (R00t). Geometrically possible
    encounters are stored as compact candidates.
    Cross-section evaluation and stochastic scattering
    acceptance are deferred until candidates are extracted
    from the chronological heap.}
    \label{fig:reorganized_cpu_architecture}
\end{figure}

The reorganized implementation separates the geometrical identification of possible encounters from the physical decision to scatter, as illustrated in Fig.~\ref{fig:reorganized_cpu_architecture}. The \texttt{ThrustRescattering} plugin provides both CPU and GPU paths for constructing these geometrical candidates.

The algorithm first constructs an internal array of hadrons containing the quantities needed for candidate evaluation. Each entry stores the particle's four-momentum, production vertex, index in the \pythia~event record, and additional information required for rescattering and decays. This avoids repeatedly accessing the full \pythia~particle representation during the pairwise calculations. A possible scattering is represented by a compact
\texttt{Candidate} object containing the two hadron indices,
the squared impact parameter, and the proposed collision time,
\begin{equation}
    C_{ij} = \left(i,j,b_{ij}^{2},t_{ij}\right).
\end{equation}
Unlike the original \texttt{PriorityNode}, this representation does not store the complete collision vertex or the displaced positions of the incoming particles.

The candidate constructor evaluates the geometrical conditions described in Section~\ref{sec:rescattering}. If the encounter is possible, its collision time is recorded. Otherwise, the candidate is discarded. The total cross section and stochastic scattering acceptance are not evaluated at this stage. Valid candidates are inserted into a binary heap ordered by collision time. The heap is maintained using the standard C++ heap operations \texttt{std::push\_heap()} and \texttt{std::pop\_heap()}.

When the earliest candidate is extracted, the algorithm first checks whether the participating hadrons are still available. If either particle has already interacted or decayed, the candidate is discarded without evaluating its scattering probability. Otherwise, the total cross section is calculated, the interaction is accepted or rejected, and the physical process is selected. For an accepted scattering, the necessary collision geometry is reconstructed by invoking \pythia's low-energy collision machinery.

Deferring the physical scattering decision until candidate extraction avoids cross-section calculations and stochastic acceptance tests for candidates that become obsolete. It also reduces the amount of information stored in the heap, since the full collision geometry is reconstructed only when required. The trade-off is that geometrically valid candidates may remain in the heap even if they subsequently fail the scattering-probability test. 

The reorganized algorithm also supports incremental candidate generation. After a scattering or decay, newly produced hadrons are appended to the internal hadron array. Rather than repeating the complete pair search, the algorithm considers interactions between the new and previously existing hadrons, together with interactions among the newly produced hadrons. For $N_{\mathrm{old}}$ existing hadrons and $N_{\mathrm{new}}$ newly produced hadrons, the number of potential pairs considered during a refill is
\begin{equation}
    N_{\mathrm{refill}} = N_{\mathrm{old}}N_{\mathrm{new}} + \frac{N_{\mathrm{new}}(N_{\mathrm{new}}-1)}{2}.
    \label{eq:refill_pairs}
\end{equation}
The first term corresponds to old--new pairs, while the second corresponds to new--new pairs.

Candidates involving consumed hadrons are discarded during heap extraction. The plugin additionally provides an optional purge-and-rebuild mechanism, discussed in Section~\ref{subsec:cpu_optimizations}.

\subsection{Original CUDA/Thrust Implementation}
\label{subsec:original_gpu_algorithm}

\begin{figure}[!htbp]
    \centering
    \includegraphics[width=0.9\linewidth]
        {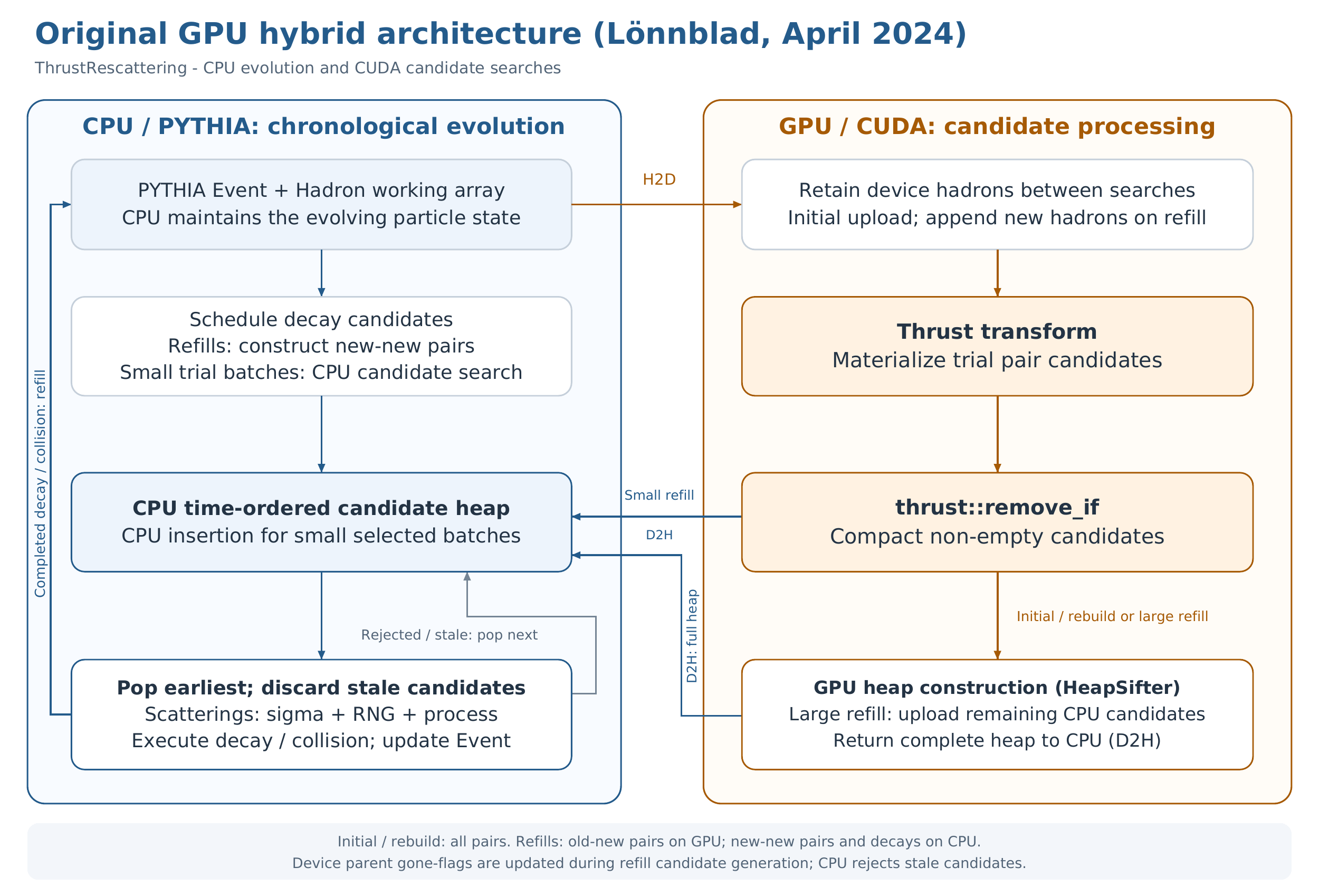}
    \caption{Original CUDA/Thrust rescattering architecture developed by L\"onnblad. The GPU evaluates geometrical scattering candidates in parallel, while the CPU retains chronological scheduling and physical event evolution. The initial and incremental candidate searches use Thrust transformations followed by candidate filtering.}
    \label{fig:original_gpu_architecture}
\end{figure}

The original CUDA/Thrust \cite{cuda, thrust} implementation extends
the reorganized CPU algorithm by offloading geometrical candidate
construction to the GPU, as illustrated in
Fig.~\ref{fig:original_gpu_architecture}. At the beginning of
rescattering, the internal hadron array is transferred to GPU
memory. Each possible pair is assigned a linear index corresponding to
an element of the upper triangular part of the hadron-pair matrix. A
mapping from this index to the two hadron indices allows candidates to
be constructed without first storing an explicit list of particle
pairs.

Candidate construction is performed using \texttt{thrust::transform}
in which each GPU thread evaluates the geometrical conditions for a
hadron pair and produces either a valid candidate or an invalid
entry. The resulting candidate array is filtered using
\texttt{thrust::remove\_if()}, which removes the invalid entries. The
surviving candidates are organized into a heap and transferred to the
CPU for chronological processing. Decay candidates are constructed on
the CPU and inserted into the same heap. It should be noted that only
events with a large number of hadrons are processed in this way, if
$N_{\text{pairs}}$ is below a given limit\footnote{This is controlled
  by the parameter \texttt{ThrustRescattering:minGPUsize}, and
  throughout this report we set it to 10000, which we found to be an
  approximate break-even limit. } we fall back to the CPU based
treatment above.

The GPU is also used during the ensuing candidate refills. When a
scattering or decay produces new hadrons, the algorithm considers the
old--new pairs and evaluates their geometrical candidates in
parallel. The original implementation transfers newly appended hadrons
to the GPU and uses \texttt{thrust::transform} followed by
\texttt{thrust::remove\_if()} to construct and filter the new
candidates (again falling back to the CPU based algorithm if the
number of pairs is below the limit above). Decays, and pairs
involving two newly produced hadrons are evaluated separately on the
CPU.

Depending on the number of surviving new candidates, the
implementation either transfers the new candidates from the GPU and
pushes them to the heap, or transfers all candidates to the GPU and rebuilds the heap there.

Although this architecture enables parallel candidate evaluation, the
repeated generation and transfer of candidate batches during event
evolution introduces substantial memory-management and synchronization overhead. Reducing this overhead is the principal objective of the
optimizations described in Section~\ref{sec:performance}.

\section{Performance Optimizations and Benchmark Results}
\label{sec:performance}

\begin{figure}[!htb]
    \centering
    \includegraphics[
        width=\linewidth,
        height=0.60\textheight,
        keepaspectratio
    ]{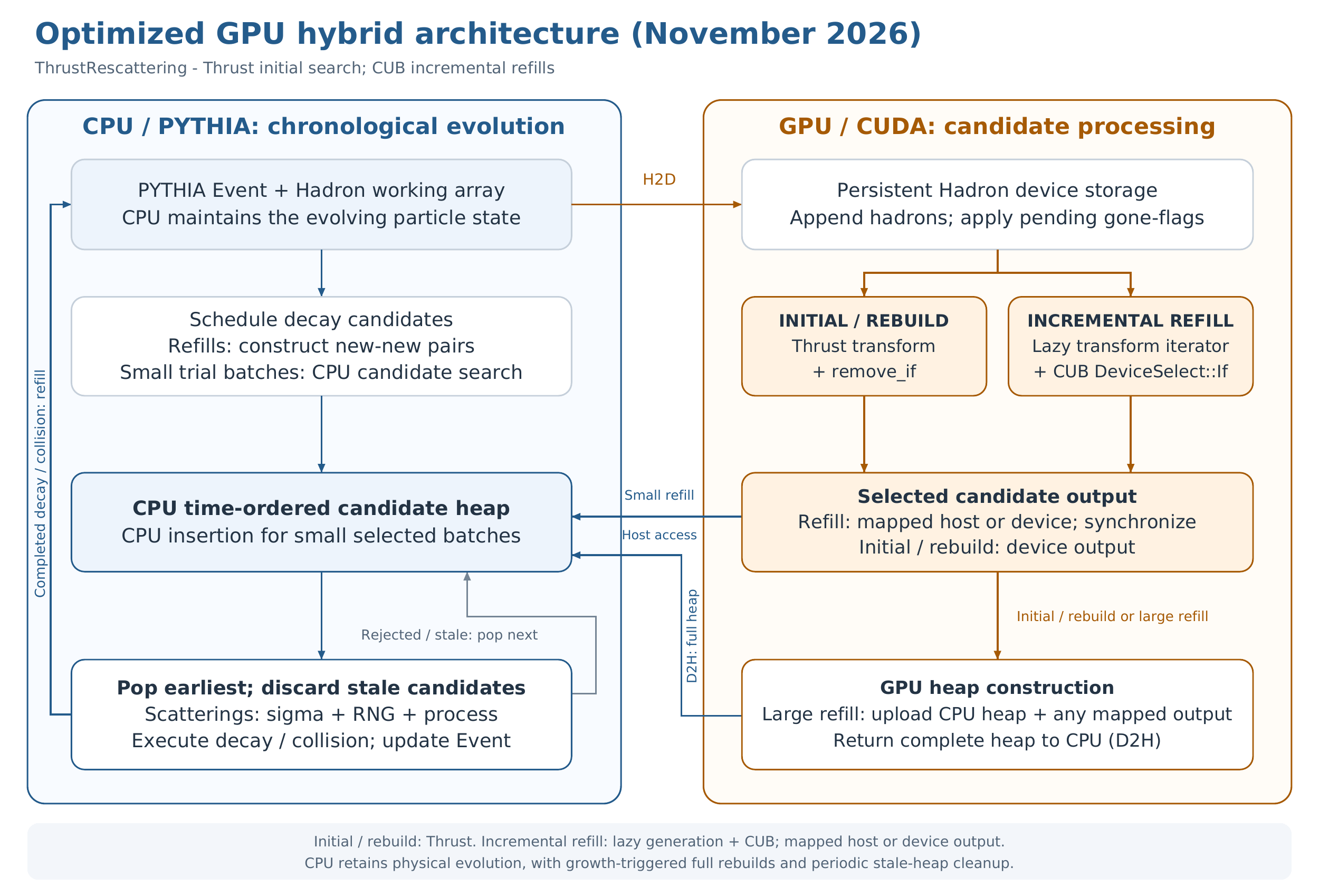}
    \caption{Architecture of the optimized GPU rescattering implementation. The initial candidate search uses Thrust, whereas incremental refills use lazy candidate generation and CUB compaction. Persistent device storage, incremental hadron updates, and mapped host memory reduce communication overhead. The CPU retains chronological evolution and physical scattering decisions.}
    \label{fig:optimized_gpu_architecture}
\end{figure}

Figure~\ref{fig:optimized_gpu_architecture} shows the final optimized implementation. We first describe the changes to GPU candidate generation and CPU candidate management, then present profiling and timing results.


\subsection{GPU Candidate Generation and Memory Management}
\label{subsec:gpu_optimizations}

\begin{figure}[!htbp]
  \centering
  \includegraphics[width=\linewidth]
  {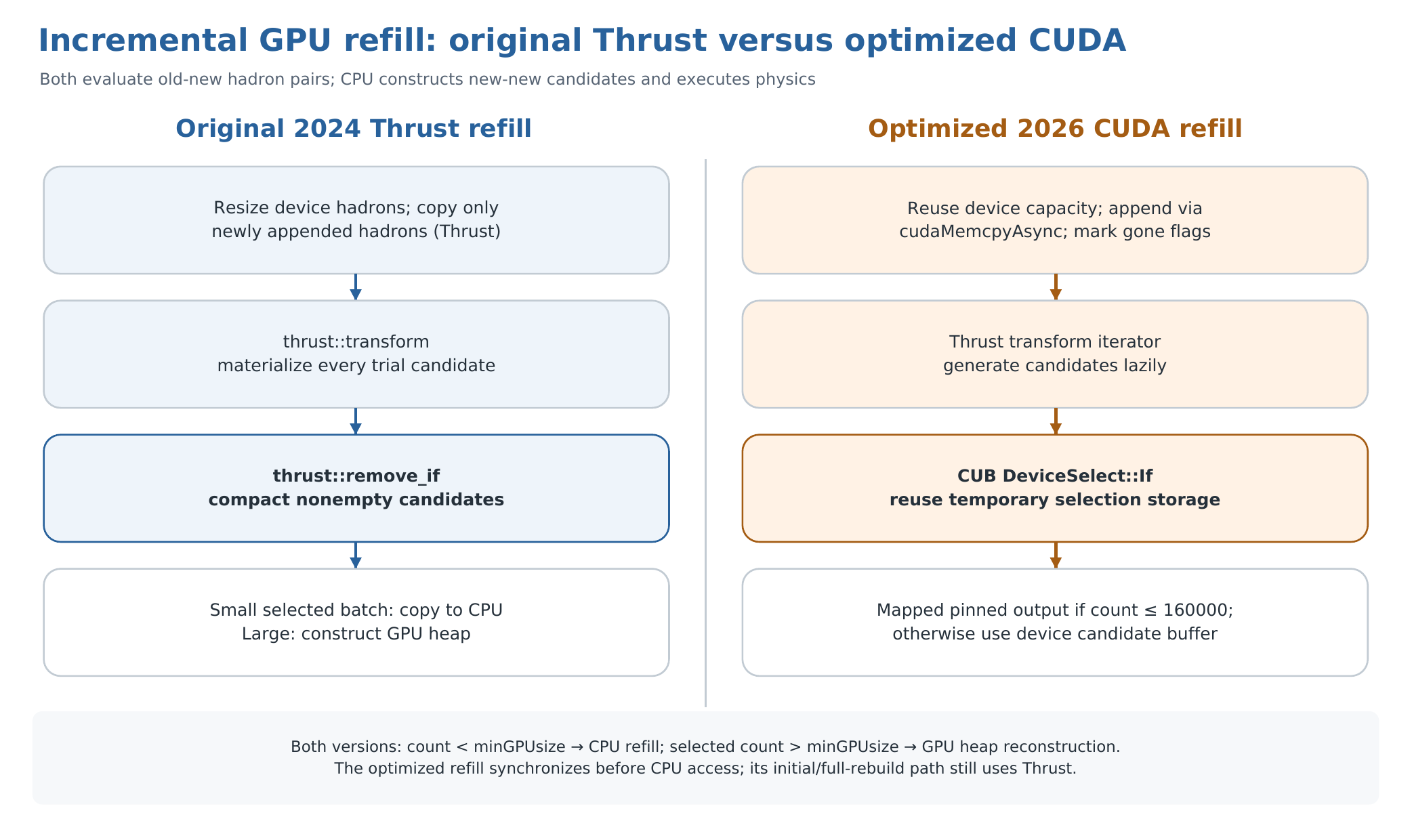}
  \caption{Comparison of the incremental GPU candidate-refill
    pipelines in the original CUDA/Thrust implementation and the
    optimized implementation. The original pipeline materializes trial
    candidates before compaction; the optimized pipeline uses a lazy
    transform iterator and CUB selection, along with reusable device
    storage and updated host--device communication. Both retain CPU
    control of chronological rescattering evolution.}
  \label{fig:gpu_refill_comparison}
\end{figure}

The initial candidate generation is untouched in the optimized
version, instead we focused on the refilling of candidates after each
decay/scattering. Here the main steps taken was to improve the
treatment of device storage, candidate construction, and host--device
communication. The changes are summarized in Fig.~\ref{fig:gpu_refill_comparison}, and consists of the following
steps:


\paragraph{Device-memory management.}
Temporary GPU storage is retained and reused across successive
candidate refills. The device-side hadron array also retains
additional capacity, avoiding repeated reallocations as the hadron
collection grows. Newly produced hadrons are appended using
asynchronous memory copies. A dedicated CUDA kernel call updates the
availability flags of hadrons that have scattered or decayed, allowing obsolete pairs to be
rejected during candidate evaluation.

\paragraph{Candidate construction and filtering.}
The original refill procedure materializes all trial candidates using
\texttt{thrust::transform} before removing invalid entries with
\texttt{thrust::remove\_if}. In the optimized procedure, a
\texttt{thrust::transform\_iterator} generates candidates lazily, and
is used in calls to \texttt{cub::DeviceSelect::If}
\cite{cubdeviceselect} that selects valid candidates directly into a
compact output array. This avoids materializing the full intermediate
candidate array.

\paragraph{Communication and synchronization.}
The selected-candidate count is written directly into \textit{mapped
  pinned host memory} \cite{cuda} which allows for easy access from
both the CPU and GPU side without explicit copying to and from the
GPU. The selected candidates are also written directly into a reusable mapped host buffer for incremental GPU refills containing at most 160\,000 old--new trial pairs. This limit was selected through performance sweeps and determines the allocated capacity of the mapped candidate buffer. Since each trial pair produces at most one candidate, applying the limit to the number of trial pairs guarantees sufficient output capacity. Larger batches use device-side candidate storage. The choice between individual CPU heap insertion and GPU heap reconstruction then depends separately on the number of
selected candidates. Unnecessary synchronization barriers are removed, while synchronization is retained where required before the CPU accesses the results.

\subsection{CPU-Side Candidate Management}
\label{subsec:cpu_optimizations}

During rescattering, the internal hadron array and chronological
candidate heap accumulate entries associated with consumed
hadrons. Although these entries can be identified and discarded, their
presence increases the cost of subsequent candidate searches and heap
operations.

The original plugin provides a purge-and-rebuild mechanism. When
enabled, the working hadron array is compacted and the candidate
collection reconstructed once the array exceeds a specified multiple
of its reference size, given by the parameter
\texttt{ThrustRescattering:purgelim}. This configuration requires
bookkeeping of previously tested hadron pairs, to avoid multiple
testing of candidates. A value of \texttt{purgelim = 1.4} gave a reasonable trade-off.

To speed things up further, the candidate-veto container was changed
from an ordered set to an unordered set. This replaces tree-based
lookup with hash-based lookup, reducing the expected cost of checking
whether a particle pair has already been considered.

Independently of the hadron purge-and-rebuild mechanism, obsolete
entries are periodically removed from the CPU candidate heap. The
remaining candidates are then reorganized into a heap, reducing the
number of unnecessary extractions encountered during subsequent
evolution.

We also found that a slight speedup of the hadronic cross section evaluation could be achieved by caching and reusing resonance information, thereby reducing the repeated access to particle-data entries.

\subsection{Benchmark Setup}
The benchmarks were conducted on the SMU SuperPOD using an NVIDIA
A100-SXM4-80GB GPU and AMD EPYC 7742 host processors. The GPU
implementation was compiled using CUDA 12.8 for the \texttt{sm\_80}
architecture. The CPU-side event evolution was effectively
single-threaded. Each timing run generated five Pb–Pb events at \(\sqrt{s_{NN}}=2.76\) TeV using fixed random seeds. Six unprofiled repetitions were performed for each configuration. We report the mean event-loop wall time and the sample standard deviation across repetitions. The reorganized CPU and GPU benchmarks use the original per-hadron regeneration-delay treatment. The revised per-candidate-pair treatment is examined in Section \ref{sec:physics_validation}; the timings reported here do not measure its performance. 

The benchmark configurations are summarized in
Table~\ref{tab:benchmark_configurations}. For all GPU configurations,
the CPU--GPU crossover threshold was fixed at \texttt{minGPUsize =
  10000}.


\begin{table}[htbp]
    \centering
    \caption{Rescattering configurations used in the performance benchmarks.}
    \label{tab:benchmark_configurations}
    \begin{tabular}{llcc}
        \toprule
        Tag & Implementation & GPU & \texttt{purgelim} \\
        \midrule
        D00t & Default \pythia & No & --- \\
        R00t & Reorganized plugin & No & --- \\
        T00t & GPU plugin & Yes & --- \\
        T20t & GPU plugin & Yes & 1.4 \\
        \bottomrule
    \end{tabular}
\end{table}

\subsection{CUDA Profiling of the Optimizations}
\label{subsec:cuda_profiling}

We used NVIDIA Nsight Systems 2024.6.2 to compare the CUDA activity of
the original April 2024 implementation (T00t) and the final optimized
implementation (T20t) \cite{nsightsystems}. Both configurations were
run under the conditions described in the preceding
subsection. Table~\ref{tab:cuda_profiling} reports whole-process CUDA
activity from one profiled execution of each configuration.

\begin{table*}[!htbp]
\centering
\caption{CUDA activity on the SMU SuperPOD A100 for the  April 2024 GPU baseline (\texttt{T00t}, purge limit~1.0) and the final optimized GPU implementation (\texttt{T20t}, purge limit~1.4). Percentage changes are relative to the baseline. Transfer volumes are in decimal MB.}
\label{tab:cuda_profiling}
\begin{tabular}{lrrr}
\hline
\textbf{Measurement}
    & \textbf{Old GPU}
    & \textbf{Optimized GPU}
    & \textbf{Change} \\
\hline
GPU kernel executions
    & 1,665,366 & 734,278 & $-55.91\%$ \\
\texttt{cudaMalloc} calls
    & 496,846 & 95 & $-99.98\%$ \\
\texttt{cudaFree} calls
    & 496,846 & 95 & $-99.98\%$ \\
Combined \texttt{cudaMalloc} and \\ \texttt{cudaFree} API time (s)
    & 250.457 & 1.294 & $-99.48\%$ \\\\
\texttt{cudaStreamSynchronize} calls
    & 2,161,526 & 243,598 & $-88.73\%$ \\
\texttt{cudaDeviceSynchronize} calls
    & 993,660 & 0 & $-100\%$ \\
\texttt{cudaMemcpyAsync} calls
    & 744,571 & 241,769 & $-67.53\%$ \\
Device-to-host copies
    & 496,151 & 318 & $-99.94\%$ \\
Device-to-host volume (MB)
    & 1,462.041 & 1,060.522 & $-27.46\%$ \\
Host-to-device copies
    & 248,420 & 241,446 & $-2.81\%$ \\
Host-to-device volume (MB)
    & 46.691 & 166.941 & $+257.54\%$ \\
Summed GPU kernel time (s)
    & 12.830 & 7.217 & $-43.75\%$ \\
\hline
\end{tabular}
\end{table*}

The April baseline issued 496,846 device allocations and an equal number of deallocations over the five events. The optimized implementation issued 95 of each. Cumulative host time inside \texttt{cudaMalloc} and \texttt{cudaFree} fell from 250.457 to 1.294~s in the profiled runs. This reduction is consistent with retaining GPU buffers and reusing temporary device storage across candidate refills.

The combined number of stream and device synchronization calls fell from 3,155,186 to 243,598, a reduction of 92.28\%. All remaining calls in these two categories were stream synchronizations. GPU kernel executions fell by 55.91\%, consistent with combining candidate generation and filtering and removing redundant GPU operations.

Device-to-host copies fell from 496,151 to 318, a reduction of 99.94\%, while the volume transferred in that direction fell by 27.46\%. In the optimized refill path, compact candidate selection and mapped pinned host memory allow the CPU to access selected candidates without issuing a separate device-to-host copy for each batch. In the host-to-device direction, the number of copies fell by 2.81\%, while the transferred volume increased from 46.691 to 166.941~MB.

The reduction in event-loop wall time is substantially larger than the reduction in summed GPU kernel execution time. This indicates that the performance of the original implementation was strongly affected by memory-management, synchronization, and communication overhead rather than solely by the cost of the geometrical calculations themselves. The increase in host-to-device transfer volume further shows that the performance improvement cannot be attributed solely to reducing the quantity of transferred data. Moreover, writes to mapped host memory do not require explicit device-to-host copy operations, so the reported copy counts do not represent all host--device communication.

\subsection{Evolution of GPU Performance}
\label{subsec:performance_evolution}

\begin{figure}[!htbp]
    \centering
    \includegraphics[width=\linewidth]
        {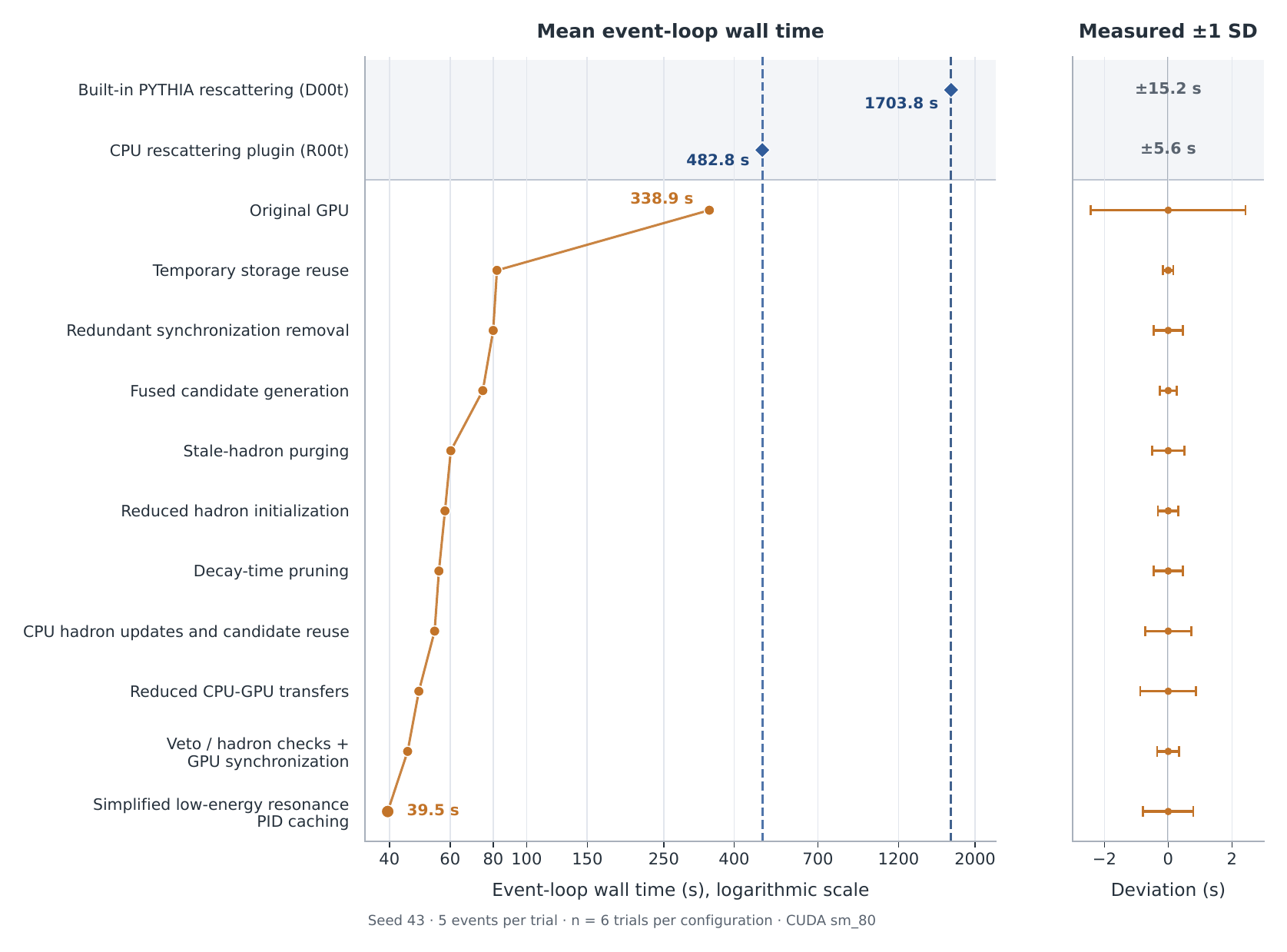}
    \caption{Evolution of five-event event-loop wall time through successive GPU rescattering optimizations on the NVIDIA A100. The default \pythia~implementation (\texttt{D00t}) and reorganized CPU plugin (\texttt{R00t}) are shown as reference measurements. The original GPU implementation and the first three optimization stages use \texttt{T00t}; subsequent stages use \texttt{T20t}, enabling the purge-and-rebuild mechanism. The optimization stages are cumulative, with each stage incorporating the changes introduced in the preceding stages. The left panel shows mean wall times on a logarithmic scale; the right panel displays GPU timing variability on an expanded scale. Error bars represent one sample standard deviation across six repetitions. }
    \label{fig:performance1}
\end{figure}

Figure~\ref{fig:performance1} shows the cumulative effect of the successive optimizations on the five-event benchmark. The original GPU implementation requires $339 \pm 2$~s. The largest reduction results from reusing temporary GPU storage, lowering the mean wall time to $82.0 \pm 0.2$~s, a reduction of approximately 76\%. This is consistent with the large reduction in device allocation and deallocation activity observed in Table~\ref{tab:cuda_profiling}.

Subsequent improvements to synchronization and candidate construction reduce the wall time to
$74.6 \pm 0.3$~s. Enabling the existing purge-and-rebuild mechanism by switching from T00t to T20t further reduces the wall time to $60.3 \pm 0.5$~s.

The remaining GPU- and CPU-side optimizations bring the final wall time to $39.5 \pm 0.8$~s, corresponding to an overall speedup of approximately a factor 8.6 relative to the original GPU implementation. The measurements in Fig.~\ref{fig:performance1} represent a cumulative optimization sequence rather than independent measurements of the contribution of each optimization.

\subsection{Comparison with CPU Implementations}
\label{subsec:performance_cpu_comparison}

\begin{figure}[!htbp]
    \centering
    \includegraphics[width=0.90\linewidth]
        {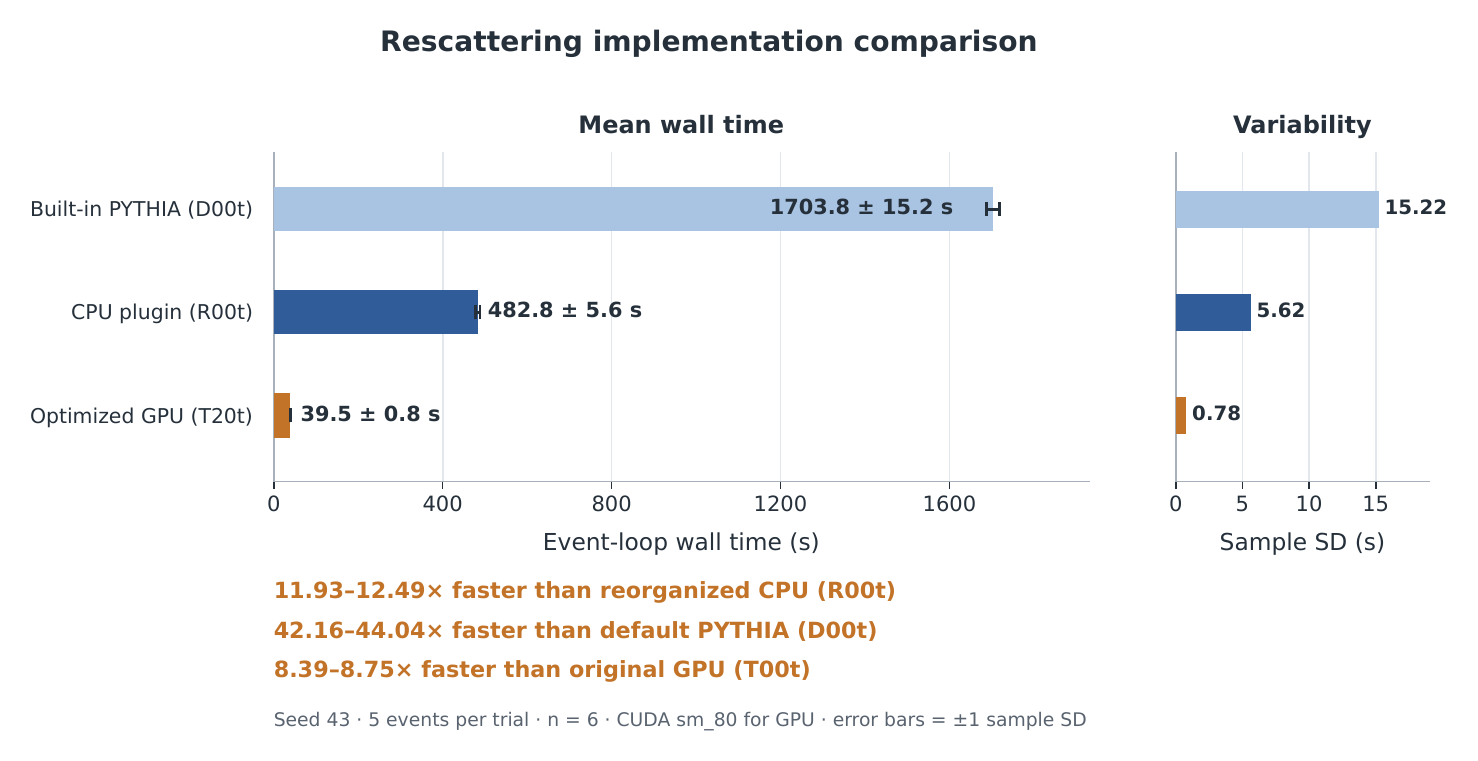}
    \caption{Five-event event-loop wall times for the default \pythia~rescattering algorithm (\texttt{D00t}), the reorganized CPU plugin (\texttt{R00t}), and the optimized GPU plugin (\texttt{T20t}) on the SMU SuperPOD. Ratios of the mean times give speedup factors of approximately $43$ relative to \texttt{D00t} and $12$ relative to \texttt{R00t}. The left panel shows mean wall times; the right panel shows sample standard deviations from six timing repetitions. The annotated speedup ranges show the ratios of mean wall times plus or minus one propagated standard deviation, obtained from the run-to-run sample standard deviations under an independence assumption. The original GPU reference time is taken from Fig.~\ref{fig:performance1}.}
    \label{fig:performance2}
\end{figure}

Figure~\ref{fig:performance2} compares the final optimized GPU implementation with the two CPU reference implementations. The mean event-loop wall times are $1704 \pm 15$~s for default \pythia (D00t), $483 \pm 5$~s for the reorganized CPU implementation (R00t), and $39.5 \pm 0.8$~s for the optimized GPU implementation (T20t).

For comparison, the standard configuration without hadronic
rescattering (\texttt{000t}) required approximately $2.7$~s for five
events under the same benchmark conditions.

For the five-event benchmark, the ratio of the mean D00t and R00t
event-loop times is 3.5. D00t samples scattering acceptance during
candidate construction. R00t defers this draw until the candidate is
extracted from the heap and after checking that both incoming hadrons are still
available. A candidate invalidated by an earlier collision can
therefore consume a random number in D00t and be discarded before that
draw in R00t. As illustrated in Section~\ref{sec:physics_validation},
the same initial seed can consequently lead to different interaction
histories and different amounts of subsequent candidate-search
work. The optimized T20t configuration gives speedup factors of 12 relative
to R00t and 43 relative to D00t. The R00t--T20t comparison includes
GPU pair evaluation, CPU-side candidate-management changes, and
activation of the purge-and-rebuild mechanism.

\FloatBarrier
\section{Physics validation}
\label{sec:physics_validation}

We investigated whether GPU acceleration and the subsequent optimizations preserve the recorded event outputs of the reorganized CPU implementation. After each validated optimization step, six output files were compared byte for byte: event summaries, selected charged-particle records, distributions of transverse momentum, pseudorapidity and rapidity, and particle yields grouped by PDG identification code. All six outputs were identical between the reorganized CPU and GPU implementations for the tested configurations.

We also compared both implementations with the default \pythia~rescattering algorithm. Default \pythia~samples the collision acceptance probability while constructing the candidate queue. The reorganized algorithm samples it when processing a queued candidate whose incoming hadrons are still available to scatter. The two algorithms therefore consume random numbers in a different order. For the chosen seed, we verified that the event record and random-number generator state agreed at entry to rescattering and differed at exit. We therefore compare the default and reorganized algorithms through their final-state distributions.

For these comparisons, we generated Pb--Pb collisions at $\sqrt{s_{\mathrm{NN}}}=2.76$~TeV using the same 200 seeds in each of four configurations, with one accepted event per seed. We ran default \pythia with hadronic rescattering disabled (\texttt{000t}) and enabled (\texttt{D00t}), the reorganized CPU implementation (\texttt{R00t}), and the optimized GPU implementation (\texttt{T20t}). We used \textsc{Rivet}~4.1.4~\cite{rivet4,yoda2} to obtain the longitudinal distributions and identified-hadron spectra. We took the final charged-hadron multiplicity directly from the generated event record. Our choice of physics observables was motivated by previous studies of hadronic rescattering in proton--proton and heavy-ion collisions \cite{rescatteringpp,rescatteringAA}.

We first examined the number of successful hadron--hadron scatterings retained in each accepted event. Each scattering was counted once using its incoming-particle pair and the corresponding parent--daughter links in the event record. Decays, rejected collision attempts, and collision histories discarded during event generation were excluded. The original reorganized implementations produced fewer scatterings than default \pythia: the ratios of event-weighted mean counts were about $0.919 $ for \texttt{R00t} and $0.918$ for \texttt{T20t}. 

This difference led us to examine the treatment of regeneration delay. With \texttt{Rescattering:delay\\Regeneration=on}, certain hadrons produced in a scattering must satisfy a stochastic waiting-time requirement before scattering again. Default \pythia~samples this delay separately for each candidate pair during candidate construction. In the original reorganized implementation, a delay was sampled once for each eligible hadron and reused for the candidate encounters that followed. This changes the correlations between the encounters involving the same hadron and can suppress early rescattering. To test this explanation, we changed the reorganized implementation to sample the regeneration delay separately for each eligible candidate pair when processing that candidate. The draws and the associated readiness check are performed on the CPU, before collision acceptance and process selection. Candidate construction uses the undelayed geometry. This change retains CPU control of the stochastic decisions while removing the shared per-hadron delay. 

With this candidate-level treatment, both reorganized implementations give a collision-count ratio to default \pythia~ of $1.002 \pm 0.001$. Table ~\ref{tab:rescattering_counts} summarizes the comparison. The collision counts, event weights, and recorded vertex and charged-particle histograms agree between \texttt{R00t} and \texttt{T20t} for all 200 seeds with the revised treatment. With the original per-hadron treatment, the CPU and GPU distributions closely overlap, although their scattering totals differ (Table \ref{tab:rescattering_counts}).

\begin{table}[tbp]
    \centering
    \small
    \begin{tabular}{llrr}
        \toprule
        Configuration & Delay sampling &
        \shortstack{Total successful\\scatterings} &
        \shortstack{Ratio of weighted\\means to \texttt{D00t}} \\
        \midrule
        \texttt{000t} & ---                & 0             & 0 \\
        \texttt{D00t} & Per candidate pair & $3\,656\,128$ & 1 \\
        \texttt{R00t} & Per hadron         & $3\,354\,345$ &
            $0.9186\pm0.0019$ \\
        \texttt{T20t} & Per hadron         & $3\,352\,498$ &
            $0.9183\pm0.0019$ \\
        \texttt{R00t} & Per candidate pair & $3\,662\,105$ &
            $1.0016\pm0.0010$ \\
        \texttt{T20t} & Per candidate pair & $3\,662\,105$ &
            $1.0016\pm0.0010$ \\
        \bottomrule
    \end{tabular}
    \caption{Successful hadron--hadron scattering counts for
    200 matched seeds per configuration. Totals are unweighted
    sums over accepted events. The final column gives ratios of
    event-weighted mean counts, with paired jackknife standard
    errors. Regeneration delay is enabled in the rescattering
    configurations. Default \pythia is unchanged between the two
    treatments of the reorganized implementations.}
    \label{tab:rescattering_counts}
\end{table}

\begin{figure}[!t]
    \centering
    \includegraphics[width=0.8\linewidth,
    height=0.44\textheight, keepaspectratio]{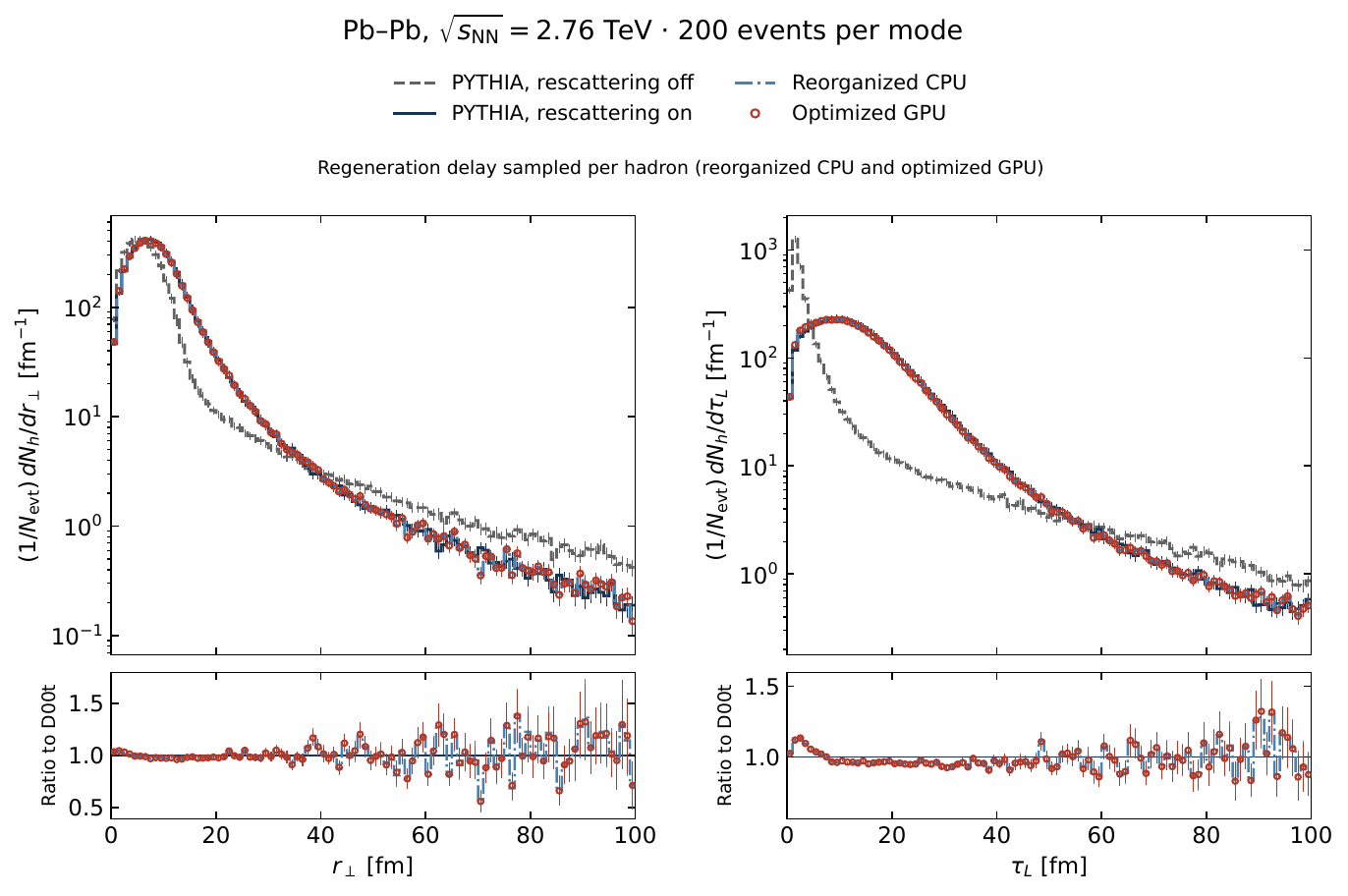}
    \caption{Event-weighted distributions of transverse production distance $r_\perp$ (left) and longitudinal invariant production time $\tau_L$ (right) for final-state charged and neutral hadrons in Pb--Pb collisions at $\sqrt{s_{\mathrm{NN}}}=2.76$~TeV, using 200 events per configuration. The reorganized CPU and optimized GPU implementations sample regeneration delay once per eligible hadron. Vertex generation is enabled in all four configurations, and the original decay settings are retained. Yields are normalized by the sum of event weights without renormalizing the displayed range. Lower panels show \texttt{R00t}/\texttt{D00t} and \texttt{T20t}/\texttt{D00t}. Error bars show one jackknife standard error, with matched seed omissions for the ratios. Open circles denote the GPU result.}
    \label{fig:spacetime_per_hadron}
\end{figure}

We next looked at the production geometry of the final-state charged neutral hadrons using the transverse production distance, $r_\perp=\sqrt{x^2+y^2}$, and the longitudinal invariant production time, $\tau_L=\sqrt{t^2-z^2}$, with $c=1$. Both quantities are expressed in fm and are extracted directly from the generated event record. Vertex generation is enabled in all four configurations, including \texttt{000t}, and the original decay settings are retained. Small negative values of $t^2-z^2$ consistent with numerical roundoff are set to zero; other negative values are excluded from the $\tau_L$ distribution. Figure~\ref{fig:spacetime_per_hadron}
shows the distributions with the original per-hadron delay sampling in the reorganized implementations. Relative to the no-rescattering reference, rescattering redistributes hadron production over transverse distance and longitudinal time. The CPU and GPU curves closely overlap, but their ratios to default \pythia~ reveal a systematic difference at small $\tau_L$, followed by a deficit at intermediate times. These are distributions of final-hadron production vertices, rather than direct distributions of scattering times. 

\begin{figure}
    \centering
    \includegraphics[width=0.8\linewidth,
    height=0.43\textheight, keepaspectratio]{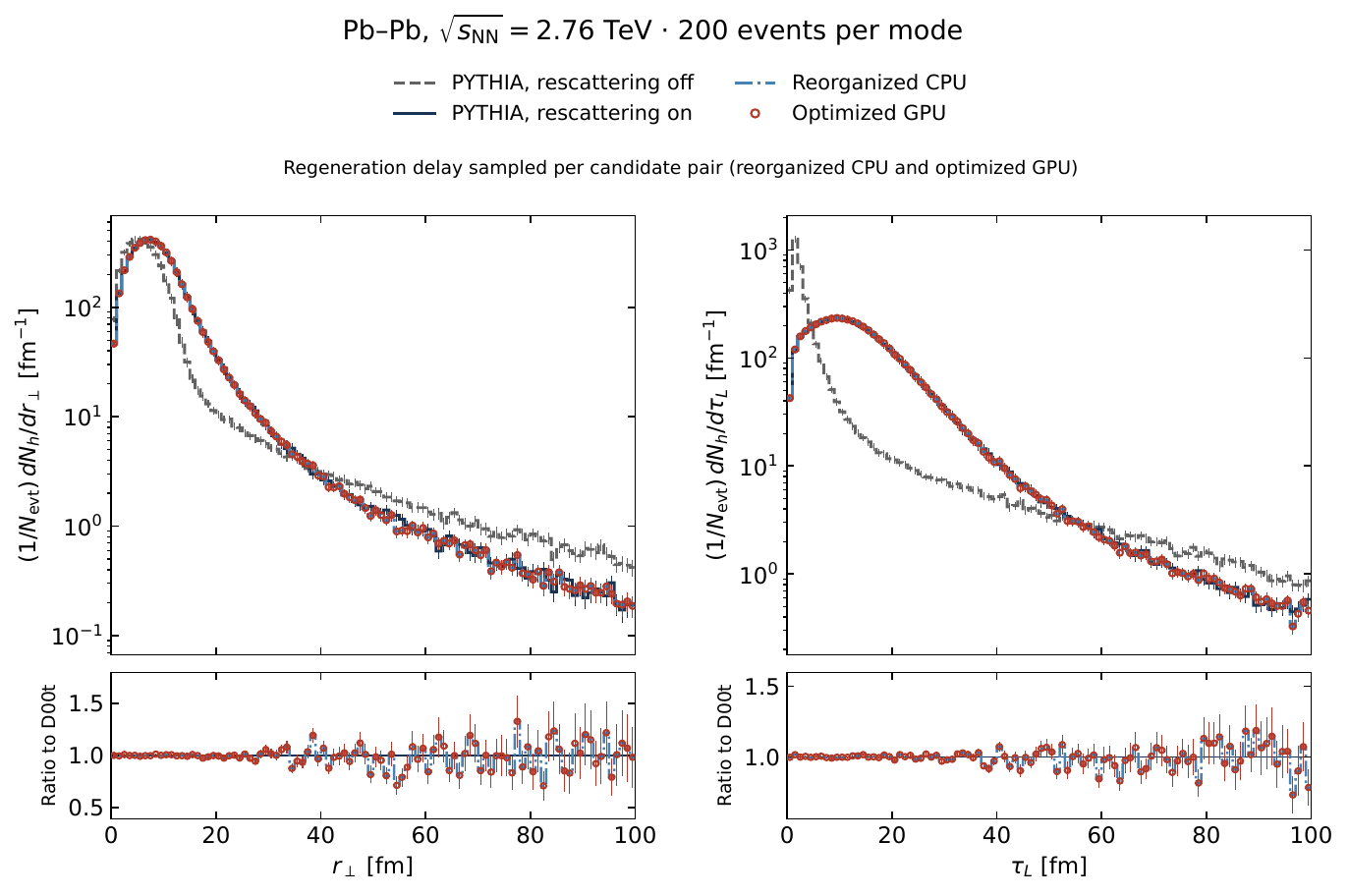}
    \caption{The production-vertex comparison of Fig.~\ref{fig:spacetime_per_hadron}, with regeneration delay sampled separately for each eligible candidate pair in the reorganized CPU and optimized GPU implementations. The stochastic check is performed when processing the candidate. Default \pythia~and the no-rescattering reference are unchanged. Corresponding panels use the same axis limits as Fig.~\ref{fig:spacetime_per_hadron}. Normalization, uncertainty estimates, and plotting conventions are also unchanged.}
    \label{fig:spacetime_per_candidate}
\end{figure}

Figure~\ref{fig:spacetime_per_candidate} repeats the comparison after introducing candidate-level delay sampling in the reorganized implementations. The default~\pythia and no-rescattering references are unchanged. The pronounced early-time pattern is greatly reduced, and the production-vertex distributions show improved agreement with default \pythia. Together with the collision-count comparison, this supports the regeneration-delay treatment as the principal source of the observed early-time discrepancy. The uncertainties grow in the sparsely populated large-distance and late-time tails.

It should be noted that our per-hadron regeneration time corresponds
better to the description of the process, both in the \pythia on-line
manual \cite{pythiaonline} and in the original description
\cite{rescatteringpp}. This is also confirmed by one of the authors,
who agrees that the effectively shorter regeneration times resulting
from a hadron having several chances to interact earlier were an
unintended consequence of the per-candidate regeneration implementation
\cite{TSprivate}.

\begin{figure}[!htbp]
    \centering
    \includegraphics[width=0.8\linewidth]{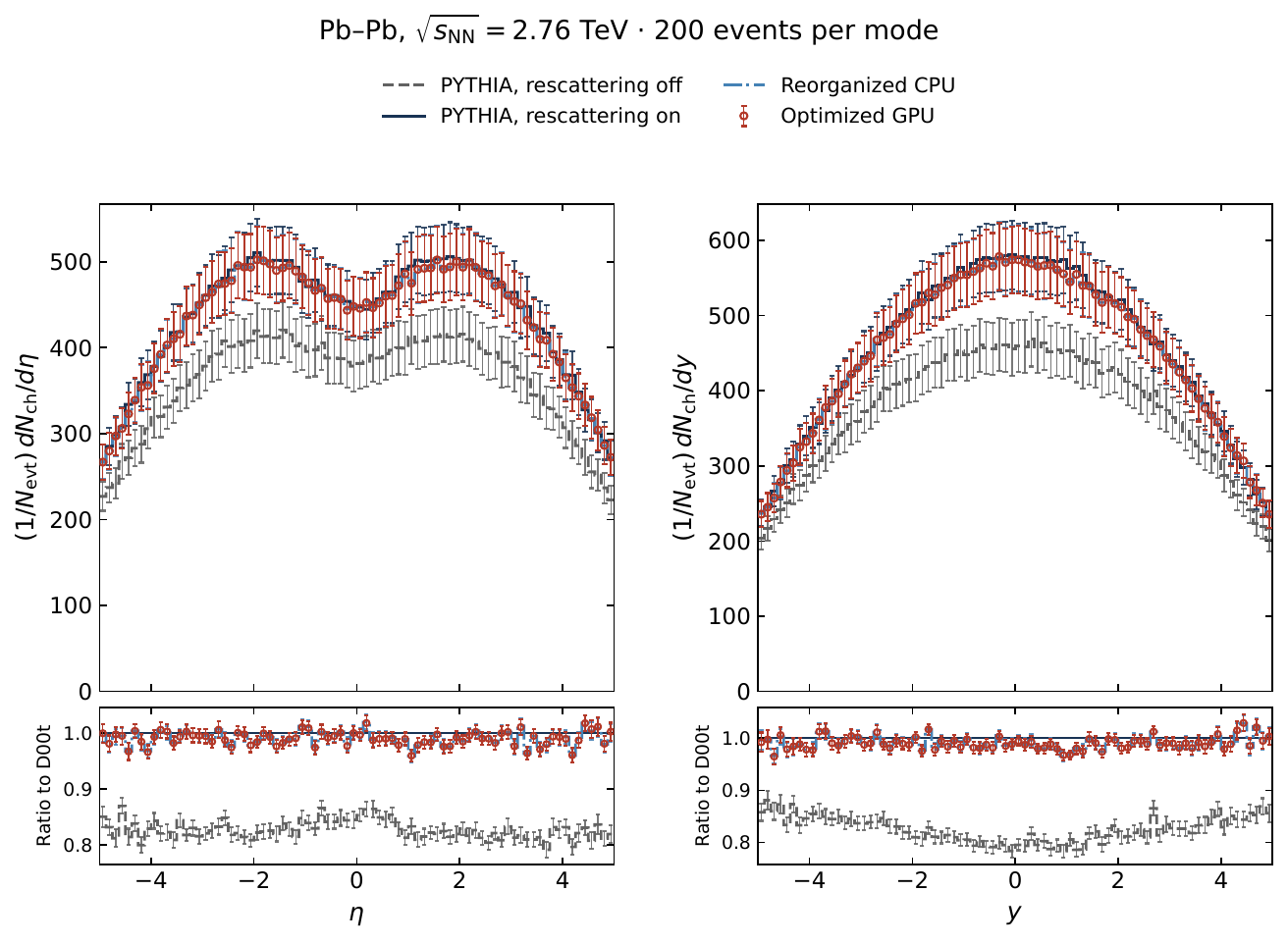}
    \caption{Charged-hadron yields per event as functions of pseudorapidity $\eta$ (left) and rapidity $y$ (right) in Pb--Pb collisions at $\sqrt{s_{\mathrm{NN}}}=2.76$~TeV, using 200 events
    per configuration. The yields include the generator event weights. Error bars show one jackknife standard error obtained by omitting one seed at a time. Open circles denote the optimized GPU result. The reorganized CPU and optimized GPU samples retain per-hadron regeneration-delay sampling.}
    \label{fig:charged_longitudinal}
\end{figure}

\begin{figure}[tbp]
    \centering
    \includegraphics[width=0.85\linewidth]{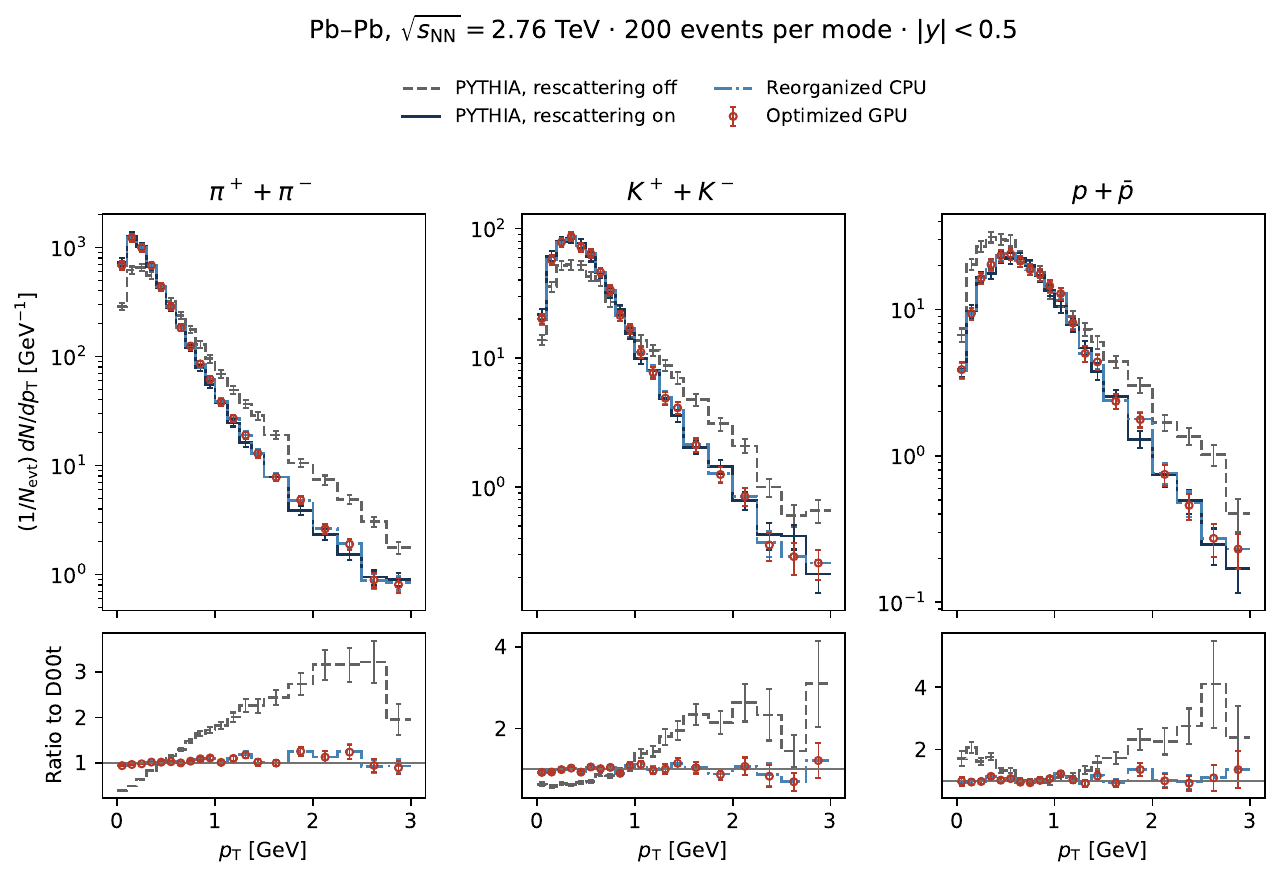}
    \caption{Event-weighted transverse-momentum spectra of $\pi^++\pi^-$, $K^++K^-$, and $p+\bar p$ within $|y|<0.5$ in Pb--Pb collisions at $\sqrt{s_{\mathrm{NN}}}=2.76$~TeV, using 200 events per configuration. The lower panels give the ratio to default \textsc{Pythia} with rescattering enabled (\texttt{D00t}). Error bars show one jackknife standard error. For each ratio, the same seed is omitted from the numerator and denominator in each jackknife sample. Open circles denote the optimized GPU result. The reorganized CPU and optimized GPU samples retain per-hadron regeneration-delay sampling.}
    \label{fig:identified_pt}
\end{figure}

Figures \ref{fig:charged_longitudinal} and \ref{fig:identified_pt} show the inclusive momentum distributions for the original per-hadron delay treatment, allowing comparison with the configuration used in the performance benchmarks.
Figure~\ref{fig:charged_longitudinal} compares the charged-hadron yields as functions of pseudorapidity and rapidity. Enabling rescattering increases the charged yield across the ranges studied. The differences among the three rescattering configurations are much smaller than the overall  change caused by enabling rescattering, and the reorganized CPU and optimized GPU distributions closely overlap.

Figure~\ref{fig:identified_pt} compares the transverse-momentum spectra of charged pions, charged kaons, and protons plus antiprotons at midrapidity. The effect of rescattering is particularly clear for pions. Around \(p_T=2.5\) GeV, the pion yield with rescattering disabled is about three times the D00t yield, while the reorganized CPU and optimized GPU spectra overlap. Relative to the sample with rescattering disabled, the yield increases in the lowest $p_{\mathrm{T}}$ bins and decreases above about $1$~GeV. The optimized GPU results reproduce the reorganized CPU spectra for all three particle species. Both implementations yield spectra similar to those obtained from default \pythia with rescattering enabled.

\FloatBarrier
\section{Discussion and Conclusions}
\label{sec:conclusions}

We have investigated and optimized a heterogeneous CPU--GPU implementation of hadronic rescattering in \pythia~8, building upon the algorithm developed by L\"onnblad. For the five-event Pb--Pb benchmark on an NVIDIA A100, the optimized implementation achieves speedup factors of approximately 8.6 relative to the original GPU implementation, 12.2 relative to the reorganized CPU implementation, and 43 relative to default \pythia. These performance measurements use the original per-hadron regeneration-delay treatment in the reorganized implementations.

Reusing temporary GPU storage gave the largest measured reduction in runtime. Subsequent changes to synchronization, communication, candidate construction, and CPU candidate management reduced it further. The reduction in event-loop wall time is substantially larger than the reduction in summed GPU kernel time, indicating that managing the repeated candidate searches accounted for much of the original runtime.

The physics validation distinguishes the effects of GPU acceleration from those of the underlying algorithmic reorganization. Checkpoint tests reproduced the six recorded output files byte for byte for the tested configurations and seeds. The extended comparison also exposed a difference in regeneration-delay sampling between the reorganized implementations and default \pythia. Sampling one delay per eligible hadron, rather than separately for each candidate pair, correlates the readiness requirements of later encounters involving that hadron. With this treatment, the optimized GPU implementation produced an event-weighted mean scattering count approximately $8.2\%$ below that of default \pythia, together with a systematic difference in the early longitudinal production-time distribution. 

Introducing a fresh regeneration-delay check for each eligible candidate pair during CPU processing substantially reduces these differences. Across 200 matched seeds, the ratio of event-weighted mean scattering counts to default \pythia~changes from $0.92$ to $1.00$. The latter is approximately $1.5$ jackknife standard errors from unity, and the production-vertex distributions show improved agreement (Figs.~\ref{fig:spacetime_per_hadron} and~\ref{fig:spacetime_per_candidate}). With the revised treatment, the reorganized CPU and optimized GPU implementations give identical scattering counts, event weights, and recorded charged-particle and production-vertex histograms for all 200 seeds. 

The inclusive momentum distributions are less sensitive to the original regeneration-delay difference. Even with per-hadron sampling retained, the charged-hadron longitudinal yields and identified-hadron transverse-momentum spectra closely overlap between the CPU and GPU implementations and remain similar to those of default \pythia~ with rescattering enabled (Figs.~\ref{fig:charged_longitudinal} and~\ref{fig:identified_pt}). Scattering counts and production geometry therefore provide complementary validation observables that expose differences less apparent in these inclusive spectra. 

The measured speedups depend on the generated events, the candidate-management configuration, and the computing hardware. Further studies across different collision systems, event multiplicities, and GPU architectures would determine how broadly the present speedups persist. For the profiled per-hadron configuration, the final five-event profile still recorded 243,598 stream synchronizations (Table~\ref{tab:cuda_profiling}), motivating further investigation of the launch and synchronization overhead associated with incremental candidate refills.

\section*{Acknowledgments}
We thank Southern Methodist University for providing computing resources on the SMU SuperPOD. We also thank the National Energy Research Scientific Computing Center (NERSC) for providing access to Perlmutter during the early stages of this work. 

Bhandari thanks the MCnet Collaboration and the LHC Physics Center at
CERN (LPCC) for the short-term studentship that enabled him to pursue
this project at CERN and for its support throughout his stay. He is
grateful to Saptaparna Bhattacharya and Fred Olness for their
guidance, thoughtful comments, and discussions throughout the
studentship. Dipesh Bhandari’s travel to CERN was supported through
Prof. Bhattacharya’s start-up package, provided by the Department of
Physics and the Dedman College of Humanities and Sciences at Southern
Methodist University.

Lönnblad thanks the CERN Theoretical Physics Department for their
support and hospitality during this project.

\section*{Code and data availability}
The code used in this project will be made available as an easy-to-use
plugin from the Pythia-Contrib \cite{Assi:2026vsh} repository at
\href{https://gitlab.com/groups/pythia8-contrib/HAHRPS}{https://gitlab.com/groups/pythia8-contrib/HAHRPS}.

\bibliographystyle{utcaps}
\bibliography{references}

\end{document}